# Titanium-based ceramic dielectric resonators for use in 1.45 GHz room-temperature masers

*Yongqiang Wen[1], Margaux Rouaud[2], Michael Newns[1], Despina Achilleos[1], Sergey Siaber[1], Shilin Xu[3], Wentao Wang[4], Max Attwood[1,5], Wern Ng[6], Stephen M. Hanham[1], Mark Oxborrow[1], Daan M. Arroo[1], Neil Alford[1*]*

*[1] Department of Materials, Imperial College London, Exhibition Road, London SW7 2AZ*

*[2] ENSICAEN 6 boulevard Maréchal Juin*

*[3] Department of Chemistry, University of Edinburgh, UK*

*[4] Department of Physics, The Chinese University of Hong Kong*

*[5] Department of Chemistry, Massachusetts Institute of Technology, Cambridge, MA, 02139, USA*

*[6] Department of Chemistry, University of California, Berkeley, CA, USA*

E-mail: Corresponding author Neil Alford n.alford@imperial.ac.uk

Authors’ contact details

Yongqiang Wen yongqiang.wen15@imperial.ac.uk ORCID:0009-0002-1428-7623

Michael Newns michael.newns15@imperial.ac.uk ORCID:0000-0002-2454-3777

Mark Oxborrow m.oxborrow@imperial.ac.uk ORCID:0000-0003-3922-0863

Despina Achilleos despina.achilleos21@imperial.ac.uk

Daan Arroo d.arroo14@imperial.ac.uk ORCID: 0000-0002-1031-4965

Stephen M. Hanham s.hanham@imperial.ac.uk ORCID:0000-0002-6118-8719

Neil Alford n.alford@imperial.ac.uk ORCID: 0000-0003-1374-7851

Sergey Siaber s.siaber15@imperial.ac.uk ORCID:0000-0002-5395-7645

All the above are at the Department of Materials, Imperial. Exhibition Road, London, SW7 2AZ

Margaux Rouaud – ENSICAEN, 6 boulevard Maréchal Juin – CS 45053, 14050 Caen Cedex 4 France margaux.rouaud@ecole.ensicaen.fr

Wern Ng - University of California Berkeley, 208 Stanley Hall, CA 94720 United States, Wern Ng wern.ng@berkeley.edu ORCID:0000-0002-7550-4065

Max Attwood - Department of Chemistry, Massachusetts Institute of Technology, Cambridge, MA, 02139, USA Attwood, Max J D Max Attwood attwoodm@mit.edu ORCID:0000-0001-6375-2726

Department of Materials, Imperial. Exhibition Road, London, SW7 2AZ

Shilin Xu – School of Chemistry, University of Edinburgh, Edinburgh, EH9 3FJ, UK, Shilin Xu Shilin.Xu@ed.ac.uk ORCID: 0000-0003-0658-2585

Wentao Wang – Department of Physics, The Chinese University of Hong Kong, Shatin, NT, Hong Kong, Wentao Wang 1155246290@link.cuhk.edu.hk ORCID: 0009-0001-6404-610X

Funding: EPSRC grants EP/V001914/1 and EP/Y00471X/1, Imperial Royce Facilities funded under EP/P02520X/1 Sir Henry Royce Institute - Imperial Build and Equipment

# Table of Contents

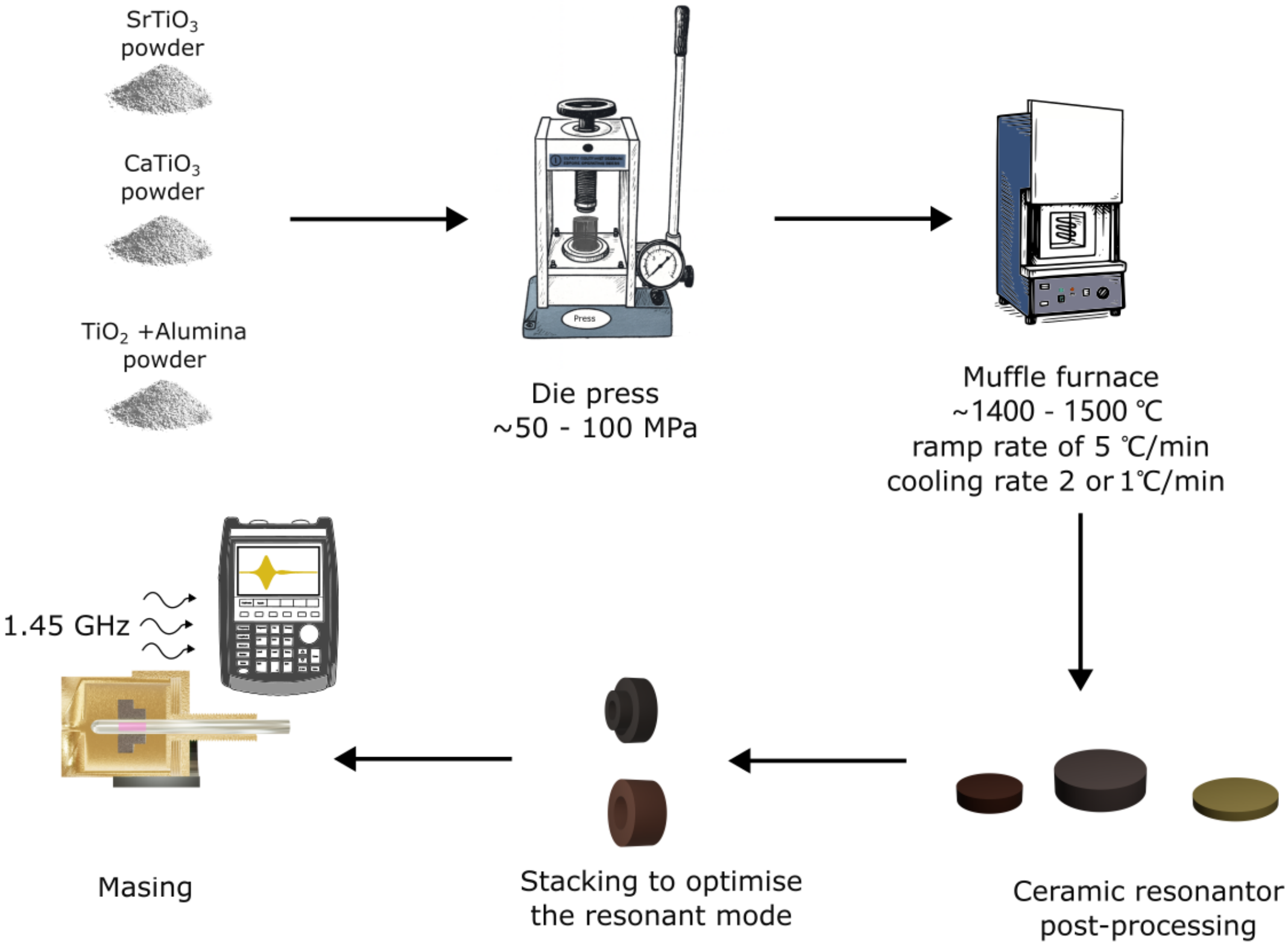

## Summary

We demonstrate the use of ceramic processing methods to fabricate dielectric resonators for room temperature, Earth’s magnetic field masers. These devices require materials combining low microwave dielectric loss and high dielectric constant, enabling both resonator miniaturization and strong confinement of the resonant electromagnetic mode. In addition to offering substantial reductions in fabrication cost, ceramic processing provides access to a broad range of material compositions that are impossible to realize as single crystals. This paves the way for easily manufacturable devices possessing the resonator properties needed for such room temperature masers.

# Abstract

MASERs (Microwave Amplification by Stimulated Emission of Radiation) enable low-noise microwave amplification and offer potential benefits for a range of radio-frequency and microwave applications. Here, we demonstrate a room-temperature, Earth’s-field maser using pentacene-doped para-terphenyl as the gain medium, operating in pulsed mode at 1.45 GHz. We focus on the dielectric resonator used to concentrate the microwave magnetic field around the gain medium. Previous dielectric resonators used for pentacene-doped para-terphenyl (Pc:PTP) masers at this frequency have been costly single crystals of sapphire or strontium titanate. We show that straightforward pressureless sintering can produce ceramic $TiO_2$, $SrTiO_3$ and $CaTiO_3$ resonators with high permittivity and low microwave loss. The $TiO_2$ and $SrTiO_3$ resonators supported masing, whereas $CaTiO_3$ did not, consistent with their calculated cooperativities relative to the masing threshold. Ceramic processing substantially reduces fabrication cost while opening up a route to further optimization by allowing compositions that are difficult or impossible to achieve in single-crystal materials.

# 1. Introduction

The first solid-state maser capable of room-temperature and Earth’s magnetic field operation at 1.45 GHz used pentacene-doped para-terphenyl (Pc:PTP) as the gain medium. The dielectric resonator used was a sapphire ring[1] with outer diameter (*OD*) 60 mm, inner diameter (*ID*) 20 mm and height 40 mm. This was subsequently miniaturized by replacing the sapphire (relative permittivity $\varepsilon_r$ ~9.4 perpendicular and $\varepsilon_r$ ~11.6 parallel to its c-axis at room temperature) with a single crystal of strontium titanate (STO) with a relative permittivity of 318[27]. Although STO has greater dielectric loss than sapphire, its much higher permittivity compensates for this by reducing the electromagnetic mode volume. The resulting increase in the ratio of the quality factor to the mode volume leads to a Purcell enhancement, which is a figure of merit of emission enhancement in the resonator, roughly an order of magnitude larger than that achieved using sapphire [2]. Dielectric-resonator design is therefore central to improving maser performance and reducing device size. However, the single-crystal resonators used in 1.45 GHz Pc:PTP masers remain costly with restricted compositions, motivating the development of lower-cost ceramic alternatives.

Recent work by Xiang et al.[3] demonstrated a pentacene maser which used a metallic split-ring resonator, but this was not able to match the high Purcell factors achieved with dielectric resonators. Working with a diamond gain medium, Day et al.[4] reported the use of a ceramic dielectric resonator with relative permittivity of around 30. Their device operated at 9.8 GHz in continuous wave mode amplifier and used diamond as the gain medium. However, for operation at 1.45 GHz, it is necessary to target resonators with relative permittivities of $\varepsilon_r$ ~100 and above in order to miniaturize the device, since resonator diameter is proportional to $1/\sqrt{\varepsilon_r}$. In this paper we examine three materials: $TiO_2$ with $\varepsilon_r$ ~100, $SrTiO_3$ (STO) with $\varepsilon_r$ ~300 and $CaTiO_3$ (CTO) with $\varepsilon_r$ ~170 (relative permittivities at zero porosity, see references [5, 6]) for possible use as the dielectric resonators at 1.45 GHz. Sintered dielectrics have the potential to be far less expensive than single crystals however, the most important advantage is that they can be made with compositions that cannot be obtained in single crystal form. This means that key dielectric properties such as the relative permittivity, dielectric loss tangent and the temperature coefficient of the relative permittivity, which governs the temperature coefficient of resonant frequency, can be tuned – an option not possible with single crystals or metallic resonators. The materials we selected for this study were optimized for relative permittivity and unloaded quality ($Q$) factor, and not for temperature coefficient of permittivity, but there are a range of ceramic compositions that can be identified that optimize the temperature coefficient[5] and this capability expands enormously the options available for new devices based on room temperature Earth’s magnetic field masers.

# 2 Microwave dielectric properties of $TiO_2$, CTO and STO

## 2.1 $TiO_2$

The use of $TiO_2$ for use in microwave devices was first reported in the 1960s when Cohn showed that $TiO_2$ dielectrics could be used to make bandpass filters [7] taking advantage of the fairly high relative permittivity and low microwave dielectric loss. The dielectric properties of sintered $TiO_2$ (rutile phase) have been reported previously [8,9]. The $\varepsilon_r$ of sintered high purity $TiO_2$ is around 100 and the $Q$ factor shows that dense, high purity $TiO_2$ exhibits a high dielectric loss, with a figure of merit $Q \cdot f < 6000$ GHz ($Q \cdot f = Q \cdot$ resonant frequency in GHz). This is attributed to the formation of oxygen vacancies and it has been demonstrated[8][9] that doping with a range of divalent and trivalent acceptor cations with ionic radii between 0.5 and 0.95 Å greatly decreased dielectric loss and enabled $Q \cdot f$ of around 50,000 GHz ($Q = 16,000$ at 3 GHz). A comparison of single crystals with polycrystalline ceramics as a function of temperature for certain dielectrics including $TiO_2$ indicated that there was little difference in the room temperature dielectric loss [10]. A further study on the influence of grain boundaries on microwave dielectric loss showed that, at room temperature, there was no reduction in the $Q$ factor due to the presence of a grain boundary and that impurities, which are swept to the grain boundary during sintering, dominate loss [11]. This provided the motivation to experiment with sintered $TiO_2$ as the resonator for masing at 1.45 GHz.

## 2.2 $SrTiO_3$

The available information for STO largely describes doping of STO to increase conductivity [12, 13] and most of the publications explore low frequency properties at a few kHz. However, to achieve high Q factor for masing, lower conductivity with minimal free electrons are required to lower resistive loss. The main control factor is to reduce oxygen vacancies, which leads to reduction from $Ti^{4+}$ to $Ti^{3+}$. For example, Moos et al. [14] look at the defect chemistry of donor doped and undoped STO with a view to maximizing conductivity and again at low frequencies. Waser also investigated quenching of STO [15] showing an increase in oxygen vacancy concentration the higher the quench temperature – this points to the necessity for slow cooling from high temperature in order to avoid this oxygen deficiency. Fang et al [16] explored the use of STO in water splitting and suggested using dopants to suppress $Ti^{3+}$ formation – serendipitously they found that their alumina crucible supplied $Al^{3+}$ which they suggested may be located around the vacancy ion, contributing to the formation of a center for localizing defect charge, suppressing the reduction of $Ti^{4+}$ to $Ti^{3+}$. This was attempted for the present work based on previous success with suppressing $Ti^{3+}$ formation in $TiO_2$ ceramics [8,9] but no improvement was observed. One of the few references to the microwave dielectric properties of sintered STO is from Wise et al.[17] who report a $Q$ for $SrTiO_3$ of 2460 (1.22 GHz) and a rather low $\varepsilon_r$ of 190 suggesting that their STO may have contained some porosity. Since their study was focused on the temperature coefficient of frequency this was not a key consideration. We note that the residual porosity in the ceramic STO used in this study was around 10% which reduced the relative permittivity[18].

## 2.3 $CaTiO_3$

There are few references describing the microwave dielectric properties of CTO. Wise et al [17] studied $CaTiO_3$ reporting a $Q$ of 8700 (1.49 GHz) and $\varepsilon_r$ of 162. Lee et al. [19] explored CTO in thin film form and obtained a $\varepsilon_r$ of 160 and loss tangent of $3 \cdot 10^{-3}$ at 1- 6 GHz. Feteira et al [20] obtained a $Q$ of 3570 at a frequency of 3.1 GHz in ceramics made by a mixed oxide route and sintered in air. Rajput et al. [21] used a mixed oxide route recording a $Q \cdot f$ of 4020 GHz at an unspecified frequency and $\varepsilon_r$ of 145.97. Finally, Zahman et al. [22] recorded a $Q$ of 3236 at 2.5 GHz but also recorded an extremely low $\varepsilon_r$ of only 33 casting some doubt on the reliability of the measurement technique – they used impedance analysis, not vector-network-analyzer-based resonant techniques, with no information given as to the test structure.

# 3. Methods

## 3.1 Manufacture of the dielectric resonators

The $TiO_2$ powder was mixed with 1 wt.% alumina powder (AKP 30, Sumitomo Chemical, purity of over 99.99 %). The purpose of adding alumina to some of the $TiO_2$ discs before sintering was to act as a compensation agent, preventing the $Ti^{4+}$ from being reduced to the $Ti^{3+}$ during the sintering process[8,9]. As will be seen later this was only partially successful.

The STO and CTO powders were processed as-received. The powders were die-pressed in a stainless-steel die under controlled pressures spanning approximately 50 MPa to 100 MPa using a range of die sizes from 18 mm to 25 mm diameter. The pressed discs were then sintered in air in a muffle furnace at a temperature of 1400 ℃ to 1500 ℃ with a ramp rate of 5 ℃/min and cooling of either 2 or 1 ℃ /min with a dwell of 2 hrs or 4 hrs at 1400 ℃ or 1500 ℃. This sintering regime produced $TiO_2$ with a residual porosity of ~1-2%, CTO with porosity of 3-5% and STO discs with residual porosity of ca 10%. The porosity is estimated by taking the ratio of the measured density to the theoretical density of the ceramics.

The average grain size of the $TiO_2$ disc sample was 48 μm with a standard deviation, $\sigma$, of 34 μm and the average grain size of the CTO was 3.2 μm with $\sigma$ = 1.9 μm. The grain sizes of the STO were smaller (0.5 – 1.8 μm with $\sigma$ = 0.7 – 0.9 μm and this can be explained by the fact that near full density was not achieved). This is expected: Kingery notes that usually densification continues by a diffusion process until about 10% porosity is reached; at that point rapid grain growth occurs by secondary recrystallization, and the rate of densification is sharply reduced [23]. In fact, for all these materials we did not observe a dependence of the dielectric loss on the grain size of the ceramic. A 5 mm diameter hole was drilled into the center of the ceramic discs with a diamond drill in order to accommodate the Pc:PTP gain medium. The entire workflow from powder to the end products is shown in Figure 1.

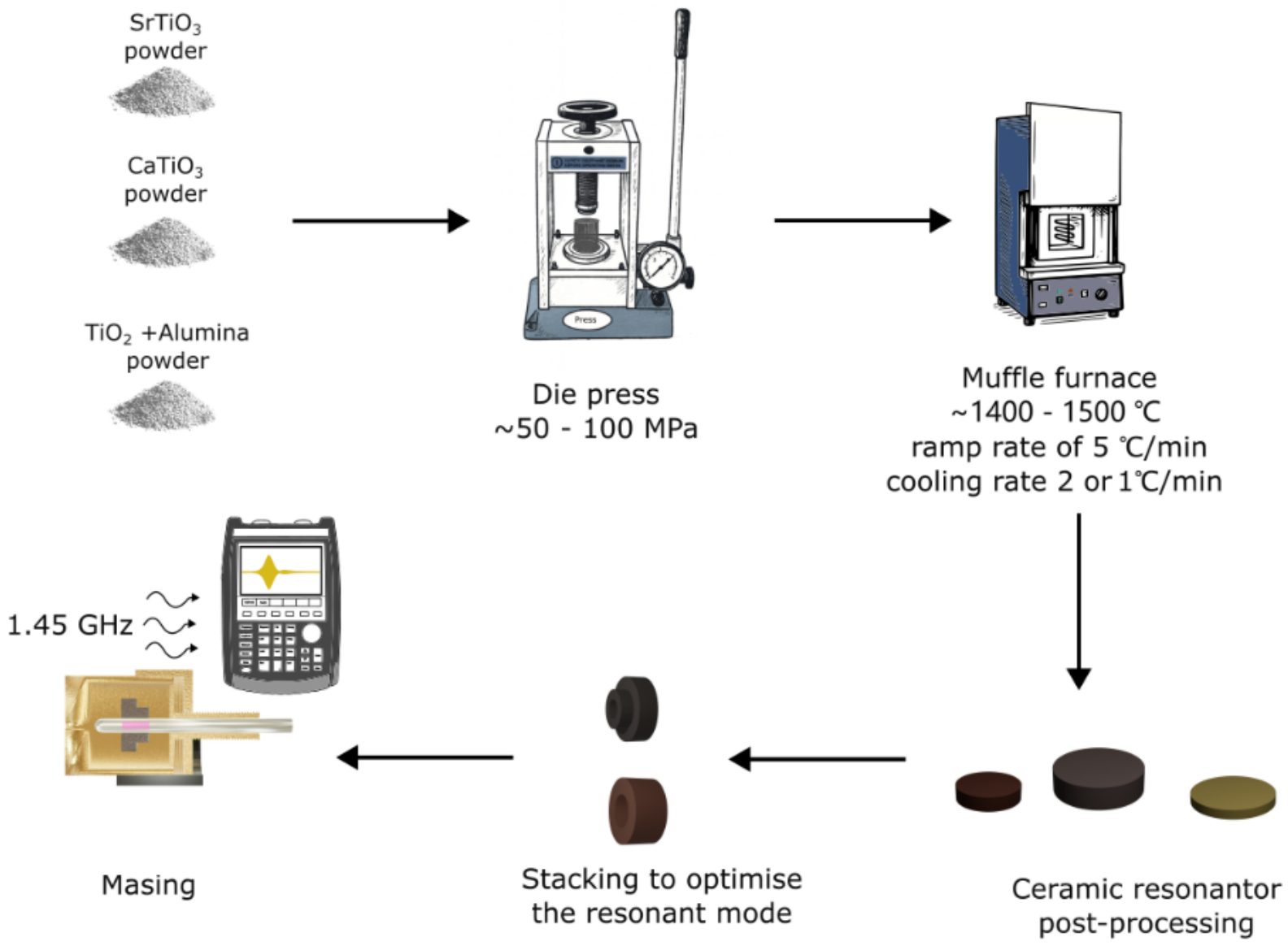

Figure 1. Schematic illustrating the fabrication and measurement process. The ceramic powder is placed in a die press with 18 mm to 25 mm diameter die and pressed at 50 MPa up to 100 MPa. The samples are sintered in air in a muffle furnace to a maximum temperature of between 1400 ℃ and 1500 ℃ for 2 hrs or 4 hrs. The sintered samples are then characterized by their $Q$ factor and relative dielectric constant using a vector network analyzer (Keysight, Fieldfox). The porosity was determined by mass and dimensions of the discs relative to the theoretical density. Different combinations of resonators were used to obtain the highest loaded $Q$ factor ($Q_L$) and resonant frequency closest to 1.45 GHz.

## 3.2 Manufacture of the pentacene doped para-terphenyl

Crystals of 0.1% (mol/mol) pentacene-doped para-terphenyl (Pc:PTP) with an *OD* of 6 mm were grown using the Bridgman method. The crystals were whittled with a sharp blade down to *OD* of 5 mm to fit in the borosilicate glass tubes. Briefly, a mixture of pentacene (99.999%, Sigma) and extensively zone-refined PTP (99.5%, Sigma) were ground together in a pestle and mortar. To prevent the pentacene from burning (and the paraterphenyl from being lost by sublimation) during crystal growth, the mixture is decanted into a thin-walled borosilicate glass tube (OD 5.2 mm, Hilgenberg GmbH) that is already flame-sealed at its bottom end. This tube is loaded with dry argon gas (at approximately 0.8 atm pressure) and then flame-sealed at its other end. The resultant sealed “Bridgman vial”[24] is then dropped through a furnace heated to 220 °C at a rate of 4 mm/hr over 3 days. The slow descent helps to form large single-crystal domains of doped molecular crystal (Pc:PTP). To ensure the growth of large single crystal domains, prior to use, one end of the tube was sealed into a sharp point. The filled tube was then sealed under argon inside a 10 mm (*OD*) borosilicate tube before being passed through a furnace heated to 220 ºC at a rate of 4 mm/hr over 3 days. The structure of the Pc:PTP and energy levels of the pentacene is shown in figure 2.

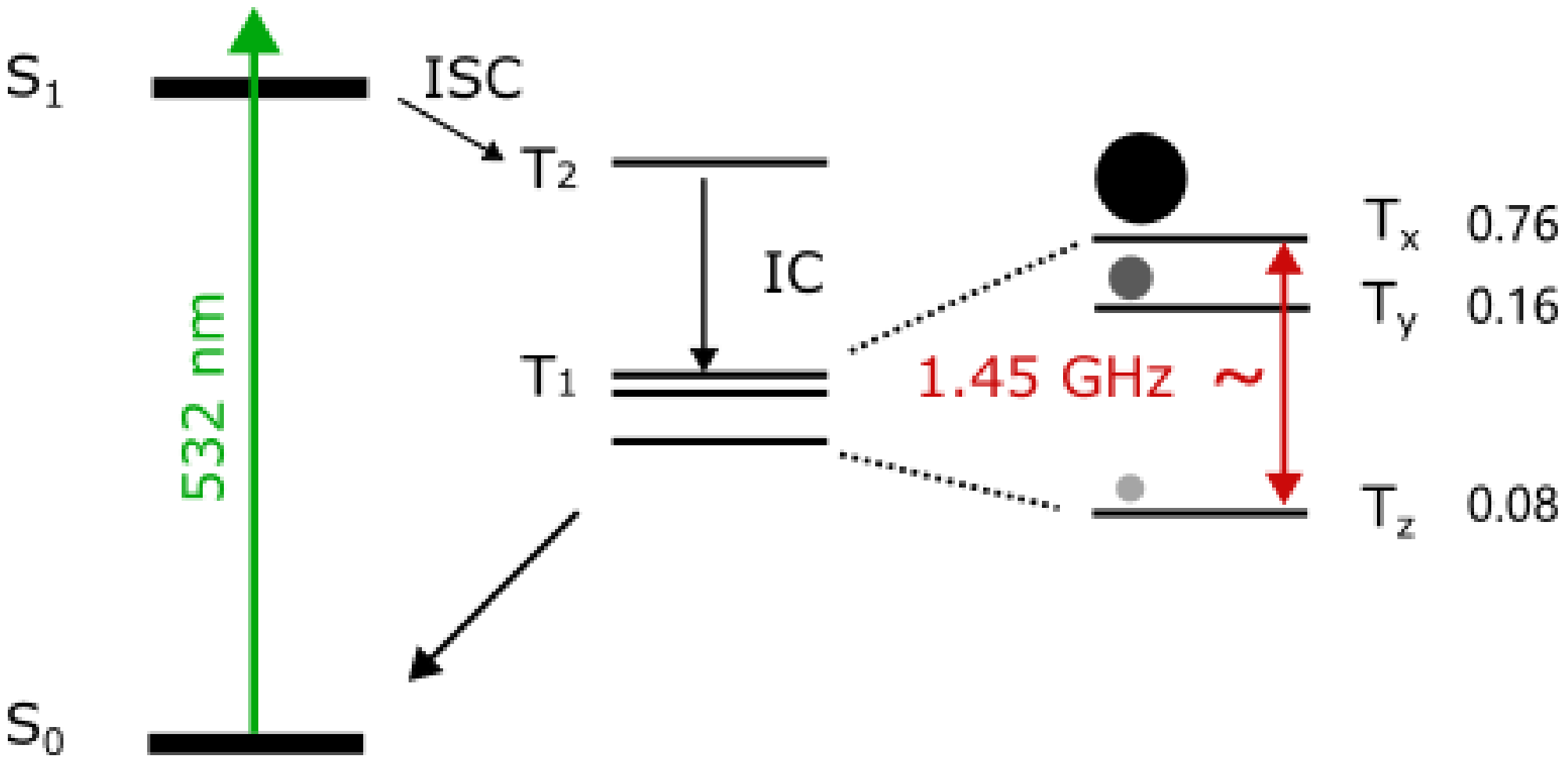

Figure 2. The energy levels and optical pumping cycle of a pentacene maser. The green laser at 532 nm is used to excite the spins from $S_0$ to $S_1$, where some spins undergo intersystem crossing (ISC) to the excited triplet state $T_2$ and internal conversion (IC) to the lower triplet state $T_1$. The $T_1$ state can be further divided into states $T_x$, $T_y$ and $T_z$. The masing transition is between the $T_x$ and $T_z$, states where population inversion is established by optical excitation.

## 3.3 Microwave Dielectric Analysis

To achieve the target frequency of 1.45 GHz we used a single $TiO_2$ ceramic disc with diameter 20.7 mm and a height of 13 mm. Resonators constructed from CTO and STO were built by stacking thin discs of each material, 20.7mm diameter for STO but with varying diameter for CTO. For example, it was found that sintered discs of CTO which individually resonated at 1.68 GHz and 1.82 GHz were capable of reaching 1.45 GHz when stacked. In principle, this approach has the added advantage of assisting oxygenation (thus improving the $Q$ factor) during the annealing process with greater flexibility to reach different frequencies of interest. The resonators were tested using a calibrated 2-port vector network analyzer (VNA) configured to measure the $Q$ factor and resonant frequency from the forward transmission coefficient $S_{21}$. The resonator was placed inside the copper cavity fitted with an adjustable top plate to fine tune the resonant frequency. To minimize losses and ensure accurate measurements, a polytetrafluoroethylene (PTFE) support with low dielectric loss tangent was placed at the center of the cavity, and the resonator was positioned on top of the support. The resonator was coupled to the VNA via two copper loops formed at the end of the connecting coaxial cables. The $\varepsilon_r$ of the STO, CTO and $TiO_2$ samples were estimated from their measured resonant frequency using COMSOL Multiphysics simulations (described in Section B of the Supporting Information) and were found to be $\varepsilon_r$ = 222, 168 and 98 respectively. The $\varepsilon_r$ of the STO would be expected to be around 300 in a sintered fully dense STO and the value that we recorded of 222 can be explained by the presence of around 10 % porosity.

## 4. Maser experimental setup

Maser experiments were attempted with all 3 ceramic resonators, using the same single 10 mm (h) x 5 mm (*OD*) 0.1% Pc:PTP crystal as the gain medium. A single crystal STO resonator (SurfaceNET (GmbH) similar to that used in previous work [25, 26, 27]) was also tested in the same set-up for comparison. Optical excitation was achieved by axial ‘end-on’ pumping of the (polished) axial face of the Pc:PTP crystal with a ns-pulsed 532nm laser (DPS-532-B CNI Laser). The crystal was held in a borosilicate glass tube, suspended along the axis of a cylindrical copper cavity with a tunable top-plate (ID 60 mm), which also passed through and supported the resonator under test. The resonator was held in place on the tube using thin PTFE tape wrapped around both ends of the dielectric, and its position with respect to the pentacene crystal was optimized in each instance. It was found that the optimal position of the resonator was such that the optically-excited axial face of the Pc:PTP crystal was positioned close to, but just before the center of its bore. The cavity $Q$ factor of the pentacene-loaded resonators was measured using the same method as described previously, with the two output ports configured as they were used in the masing experiment. The measured loaded Q factor ($Q_L$) of each resonator in this configuration is shown in Table 1. The first output port was kept attached to the VNA during measurement (but with the output turned off when the laser was on), and the second was disconnected from the VNA and attached to the Keysight DSO-X 6002A Oscilloscope (triggered through a separate photodiode, Thorlabs DET10A2) to record the maser output through direct sampling at 5 $GSa.s^{-1}$. The coupling loop forming the first output port was positioned in the cavity to be as undercoupled as was practical (resonance dip $< 0.1$ dB), such that the resonant frequency of the cavity could be conveniently tracked during measurement through its input reflection coefficient $S_{11}$ response whilst having limited loading on the cavity. The secondary output port was more strongly coupled and was tuned such that its input reflection coefficient $S_{22}$ response produced coupling coefficients of approximately 0.05 estimated from a $S_{11}$ resonance dip of ~ 0.8 dB for all resonators, measured by the VNA. The cavity frequency was tuned to 1.4492 GHz before each measurement using the tunable top plate, where the strongest maser oscillations were observed. A cross-sectional view of the cavity and the resonators is shown in Figure 3.

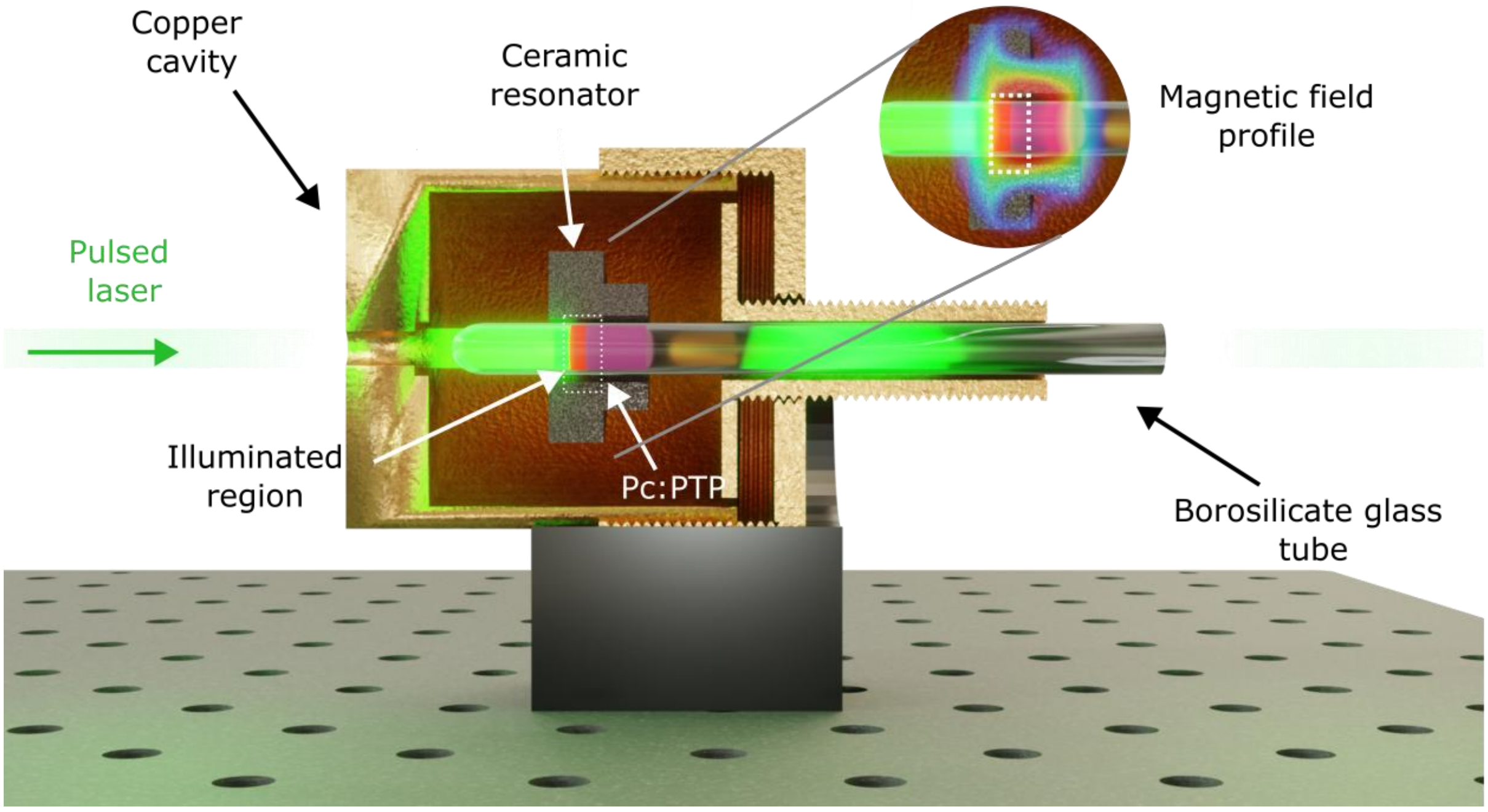

Figure 3. The rendered image of the Pc:PTP sample in borosilicate glass tube that is surrounded by a stacked ceramic resonator (stacked STO ceramic). The pulsed laser is along the resonator axis coming from the left, the green arrow, which only illuminated part of the sample. The magnetic field profile of the $TE_{01\delta}$ resonant mode is plotted on top of the resonator in the inset, the red region representing high field strength and the blue region representing a lower field strength. The $TE_{01\delta}$ resonant mode profiles are similar among all ceramic resonators.

Representative oscilloscope traces are shown in Figure 4. The output from the three resonators that supported masing was also compared with a Lotka–Volterra model and a three-level spin dynamics model, as described in Supporting Information Sections E–G. To compare the resonators, their cooperativities were estimated as $C = 4g_s^2 N_{\text{eff}}/(\kappa_s \kappa_c)$, where masing is expected for $C > 1$. For each resonator, the cavity decay rate $\kappa_c$ was obtained from its measured loaded quality factor, the single-spin coupling $g_s$ from a COMSOL-calculated magnetic mode volume, and the effective spin number $N_{\text{eff}}$ from the estimated optically generated population inversion weighted by its overlap with the simulated microwave magnetic field. The spin-dephasing rate $\kappa_s$ was calculated using the literature value of $T_2^*$. Full details are provided in Supporting Information Sections C and D.

# 5. Results

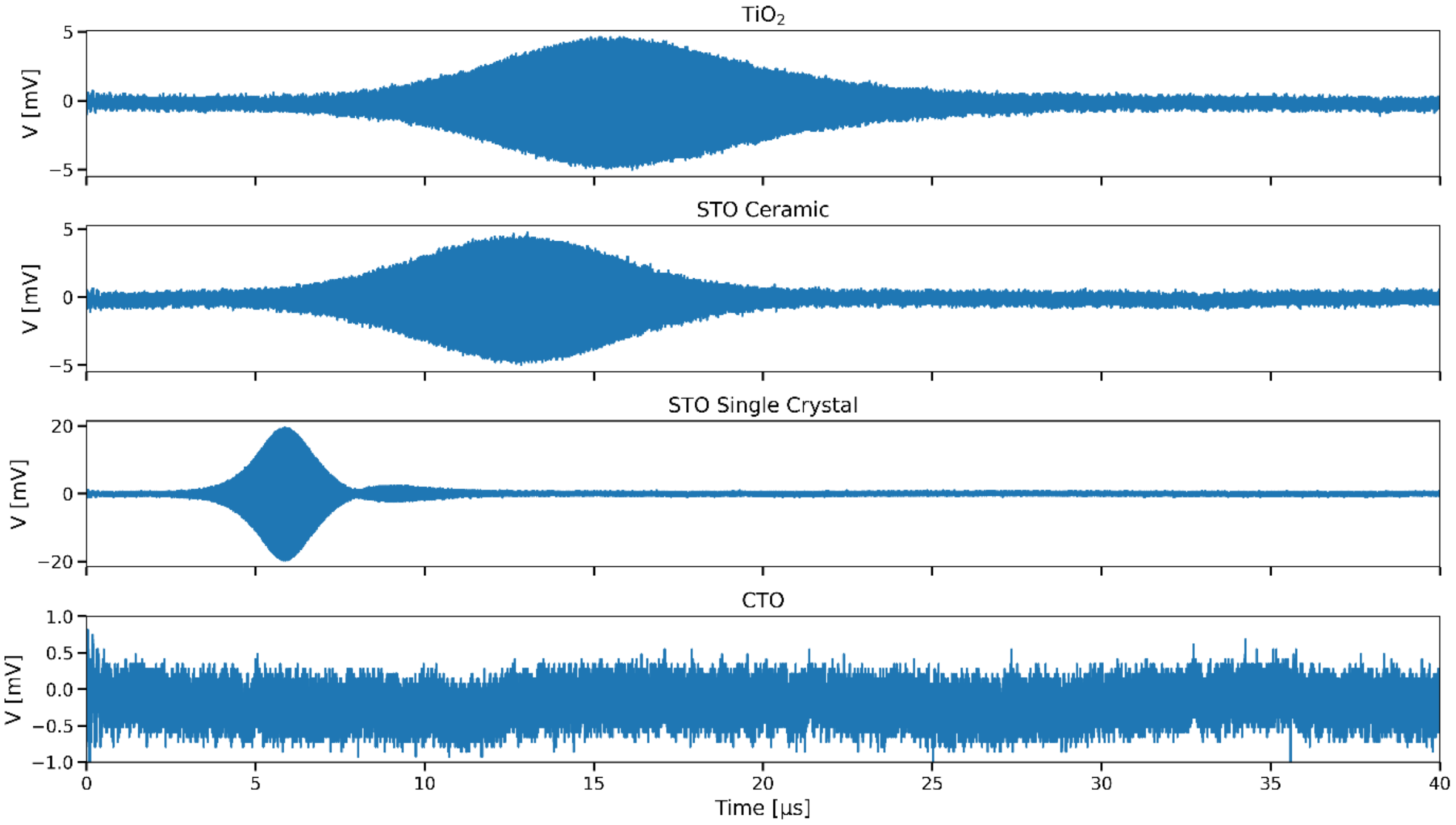

Figure 4. Representative maser bursts recorded for each resonator. The traces show the voltage produced across the oscilloscope’s 50 Ω input by the maser oscillations in the cavity directly sampled at 5 $GSa.s^{-1}$. The measurements were triggered by the output of a photodiode recording the laser flash at t = 0 (trace not shown).

Room-temperature masing was successfully demonstrated using the sintered $TiO_2$ and $SrTiO_3$ ceramic resonators, whereas no maser emission was detected from the sintered $CaTiO_3$ resonator. Representative output traces are shown in Figure 4.

The single-crystal $SrTiO_3$ reference produced the largest output, reaching an RMS peak power of approximately 3.67 µW at 5.86 µs after optical excitation. It was also the only trace to exhibit output power oscillations associated with strong coupling (Rabi oscillations). This is consistent with its estimated cooperativity, $C = 11.70$ exceeding the strong-coupling threshold, $C_{\mathrm{sc}} = (\kappa_c + \kappa_s)^2/\kappa_c\kappa_s$, estimated at 4.56 for this resonator.

By comparison, the ceramic $SrTiO_3$ and $TiO_2$ resonators produced peak powers of approximately 0.19 and 0.21 µW at 12.84 and 15.39 µs, respectively. Their calculated cooperativities, $C = 2.42$ for ceramic $SrTiO_3$ and $C = 1.26$ for $TiO_2$, exceed the $C = 1$ masing threshold but remain below their respective strong-coupling thresholds of $C_{\mathrm{sc}} = 4.66$ and $4.01$.

The build-up time and depletion times of the maser bursts follow the ordering of the calculated cooperativities. The single-crystal STO resonator, which has the highest cooperativity, exhibits rapid photon build-up followed by rapid depletion of the population inversion, producing a short and intense burst. The ceramic STO resonator has a lower cooperativity and consequently exhibits slower energy transfer between the spin ensemble and the cavity mode, resulting in a later, weaker and broader output. $TiO_2$ has the lowest cooperativity of the three masing resonators and produces the latest and most prolonged output, consistent with still slower build-up and depletion dynamics. $CaTiO_3$ has $C = 0.58$, below the masing threshold, and does not generate a detectable maser burst.

Table 1. The estimated parameters of all four resonators used in this work. From left to right: $\varepsilon_r$ relative permittivity; $Q_L$ loaded Q factor; $V_m$ mode volume; $F_p$ Purcell factor; $C$ cooperativity; $C_{sc}$ strong-coupling threshold cooperativity

| Resonators materials | $\varepsilon_r$ | $Q_L$ | $V_m$ [$10^{-7}$m$^3$] | $F_p$ | $C$ | $C_{sc}$ |
| --- | --- | --- | --- | --- | --- | --- |
| $SrTiO_3$ (STO) | 222 | 4500 | 6.36 | 171 | 2.42 | 4.66 |
| $CaTiO_3$ (CTO) | 168 | 1800 | 8.22 | 42 | 0.58 | 6.34 |
| $TiO_2$ | 98 | 11600 | 15.01 | 111 | 1.26 | 4.01 |
| $SrTiO_3$ (Single Crystal) | 318 | 5300 | 2.81 | 706 | 11.70 | 4.56 |

The contrast between the single-crystal and ceramic STO resonators particularly highlights the importance of cooperative effects. Their loaded quality factors are relatively similar, $Q_L = 5300$ and $4500$, respectively, and their passive cavity-decay times therefore differ only modestly. Nevertheless, their maser outputs have markedly different peak powers, build-up times and depletion times. Similarly, while $TiO_2$ has the highest $Q_L$ of the three masing resonators it has the lowest cooperativity, demonstrating that a high cavity quality factor alone does not ensure rapid or intense maser emission. Cooperativity, which incorporates the collective spin–photon coupling together with the spin and cavity loss rates provides a more complete qualitative account of the observed progression in maser behaviour.

The experimental RMS power envelopes were also compared with the Lotka–Volterra (LV) model and a three-level spin dynamics model, described in Supporting Information Sections E–G. The LV model reproduced the principal build-up and decay of all three masing signals and most closely described the ceramic-resonator outputs, whereas the population model better represented the sharper pulse envelope produced by single-crystal STO, the only resonator whose estimated cooperativity exceeded its strong-coupling threshold. The LV fits gave consistent spin-polarization relaxation rates of approximately $6.5 \times 10^4$ $s^{-1}$, corresponding to a relaxation time of approximately 15.3 μs. Because several fitted parameters are correlated, they are interpreted as effective model parameters which give plausible estimates of physical parameters, rather than independent measurements of the active spin number or spin–photon coupling strength.

It is noted that the maser output of the single crystal $SrTiO_3$ resonator is both lower in power and shows reduced Rabi frequency compared to previously reported systems [25] using the same dielectric. This is attributed to a reduction in the pump efficiency of the system compared with ‘side-on’ pumping [25], which is possible in transparent resonators, or invasive optical pumping.[26] More advanced pumping methodologies may therefore be expected to improve the performance of Pc:PTP masers utilizing these ceramic resonators.

Table 1 shows the key figures of merit for the resonators including the single crystal STO (STO SC). The $Q_L$ measurements are with the Pc:PTP gain medium. The $Q_L$ values for sintered STO and CTO are in reasonable agreement with the literature values noted above. The $Q_L$ of sintered $TiO_2$ is 11,600. This is substantially lower than expected and as noted above, with $Q \cdot f$ for $TiO_2$ ~50,000 GHz we would expect $Q_L$ of around 36,000 at 1.45 GHz. The recorded $Q_L$ of only 11,600 indicates there is still a degree of reduction of $Ti^{4+}$ to $Ti^{3+}$. It is interesting to note that in a fully oxygenated $TiO_2$ resonator that exhibited a $Q_L$ of 36,000 at 1.45 GHz would yield a Purcell factor of $8.9 \cdot 10^4$ and cooperativity of approximately 5.68, exceeding its strong-coupling threshold.

# 6. Conclusion

Three titanate dielectric resonators have been prepared by pressureless sintering in air: $CaTiO_3$, $SrTiO_3$ and $TiO_2$ with relative permittivities of 168, 222 and 98, respectively. The STO and the $TiO_2$ ceramic resonators enable masing with a pentacene-doped para-terphenyl gain medium but the CTO did not. This agrees with the calculation of cooperativity, the criterion for masing, which exceeds unity in STO and $TiO_2$ but does not in CTO. We note that Wise et al in reference[17] made CTO with better Q factor than reported here and it is highly likely that a CTO resonator with improved Q factor would satisfy the cooperativity >1 criterion. We also noted that $TiO_2$ has been reported to have a remarkably high $Q \cdot f$ = 50,000 GHz and such a resonator might be expected to improve the cooperativity to a value exceeding 5.68, allowing access to the strong coupling regime.

## Acknowledgements

This work was carried out under the EPSRC grants EP/V001914/1 and EP/Y00471X/1. The work was carried out using the Imperial Royce Facilities funded under EP/P02520X/1 Sir Henry Royce Institute - Imperial Build and Equipment. Thanks are due to Daniel Nardini and Russell Stracey for construction of the microwave components.

## Conflicts of Interest

The authors declare no conflict of interest.

## References

[1] M. Oxborrow, J. D. Breeze, N. M. Alford, “Room-temperature solid-state maser,” *Nature* (**2012):** 488, 353. https://doi.org/10.1038/nature11339

[2] J. Breeze, K. J. Tan, B. Richards, J. Sathian, M. Oxborrow, N. M. Alford, “Enhanced magnetic Purcell effect in room-temperature masers,*” Nat Communications* 2015, 6, 6215. https://doi.org/10.1038/ncomms7215

[3] Rongrong Xiang, Philippe Bugnon, Maliheh Khatibi Moghaddam & Romain Fleury“All-metallic magnetic Purcell enhancement in a thermally stable room-temperature maser.” Nat Commun 16, 11214 (2025). https://doi.org/10.1038/s41467-025-66016-z

[4] T. Day, M. Isarov, W. J. Pappas, B. C. Johnson, H. Abe, T. Ohshima, D. R. McCamey, A. Laucht, J. J. Pla, “Room-temperature solid-state maser amplifier,*” Physical Review X* 2024, 14, 041066. https://doi.org/10.1103/PhysRevX.14.041066

[5] M. T. Sebastian, “Chapter 2 Measurement of microwave dielectric properties and factors affecting them” *Dielectric materials for wireless communication*, First Ed., Elsevier, 2008. ISBN: 9780080453309

[6] J. M. Le Floch, M. E. Tobar, D. Cros, and J. Krupka, ‘Low-loss materials for high Q-factor Bragg reflector resonators’, Appl Phys Lett, vol. 92, no. 3, Jan. 2008, doi: 10.1063/1.2828025/118387.

[7] S. B. Cohn, “Microwave Filters Containing High-Q Dielectric Resonators ,” *IEEE G-MTT Symposium Digest*, Clearwater, FL, USA, 1965, pp. 49-54, doi: 10.1109/GMTT.1965.1122473

[8] A. Templeton, X. Wang, S. J. Penn, S. J. Webb, L. F. Cohen, N. M. Alford, “Microwave dielectric loss of titanium oxide,” *Journal of the American Ceramic Society* 2000, 83, 95. https://doi.org/10.1111/j.1151-2916.2000.tb01154.x

[9] R. C. Pullar, S. J. Penn, X. Wang, I. M. Reaney, N. M. Alford, “Dielectric loss caused by oxygen vacancies in titania ceramics,” *Journal of the European ceramic society* 2009, 29, 419. https://doi.org/10.1016/j.jeurceramsoc.2008.06.019

[10] N. M. Alford, J. Breeze, X. Wang, S. Penn, S. Dalla, S. Webb, N. Ljepojevic, X. Aupi, “Dielectric loss of oxide single crystals and polycrystalline analogues from 10 to 320 K*,” Journal of the European Ceramic Society* 2001, 21, 2605. https://doi.org/10.1016/S0955-2219(01)00324-7

[11] J. D. Breeze, J. M. Perkins, D. W. McComb, N. M. Alford, “Do grain boundaries affect microwave dielectric loss in oxides?” *Journal of the American Ceramic Society* 2009, 92, 671. https://doi.org/10.1111/j.1551-2916.2009.02932.x

[12] S. Hui, A. Petric, “Electrical properties of yttrium-doped strontium titanate under reducing conditions*,” Journal of the Electrochemical Society* 2001,149, J1. DOI 10.1149/1.1420706

[13] R. Waser, “Electronic properties of grain boundaries in SrTiO3 and BaTiO3 ceramics*,” Solid State Ionics* 1995, 75, 89. https://doi.org/10.1016/0167-2738(94)00152-I

[14] R. Moos, K. H. Hardtl, “Defect chemistry of donor-doped and undoped strontium titanate ceramics between 1000 and 1400 C “ *Journal of the American Ceramic Society* 1997, 80, 2549. https://doi.org/10.1111/j.1151-2916.1997.tb03157.x

[15] R. Waser, “Bulk conductivity and defect chemistry of acceptor-doped strontium titanate in the quenched state*,” Journal of the American Ceramic Society* 1991, 74, 1934. https://doi.org/10.1111/j.1151-2916.1991.tb07812.x

[16] F. Fang, J. Zhang, Z. Su, F. Xu, J. Li, K. Chang “Boost of solar water splitting on SrTiO3 by designing V-ions center for localizing defect charge to suppress deep trap,” *Journal of Catalysis* 2023, 425, 422. https://doi.org/10.1016/j.jcat.2023.06.011

[17] P. Wise, I. Reaney, W. Lee, T. Price, D. Iddles, D. Cannell, “Structure–microwave property relations in (SrxCa (1−x)) n+ 1TinO3n+ 1,” *Journal of the European Ceramic Society* 2001, 21, 1723. https://doi.org/10.1016/S0955-2219(01)00102-9

[18] Stuart J. Penn, Neil McN. Alford, Alan Templeton, Xiaoru Wang, Meishing Xu, Michael Reece, and Kevin Schrapel “*Effect of Porosity and Grain Size on the Microwave Dielectric Properties of Sintered Alumina” J. Am. Ceram. Soc*., 80 [7] 1885–88 (1997)

[19] B. D. Lee, K. H. Yoon, E. S. Kim, T. H. Kim, “Microwave dielectric properties of CaTiO3 and MgTiO3 thin films,” *Japanese journal of applied physics* 2003, 42, 6158. DOI 10.1143/JJAP.42.6158

[20] A. Feteira, D. C. Sinclair, M. T. Lanagan, “Structure and microwave dielectric properties of Ca1− xYxTi1− xAlxO3 (CYTA) ceramics,” *Journal of materials research* 2005, 20, 2391. https://doi.org/10.1557/jmr.2005.0289

[21] S. Rajput, S. Keshri, “Effect of A-site modification on structural and microwave dielectric properties of calcium titanate,” *Journal of Metals*, Materials and Minerals 2022, 32, 118. https://doi.org/10.55713/jmmm.v32i3.1525

[22] A. Zaman, S. Uddin, N. Mehboob, A. Ali, A. Ahmad, K. Bashir, “Effect of Zr4+ on the structural and microwave dielectric properties of CaTiO3 ceramics,” *Ferroelectrics* 2021, 577, 143. https://doi.org/10.1080/00150193.2021.1916357

[23] W. D. Kingery, H. K. Bowen, D. R. Uhlmann, *Introduction to ceramics*, First Ed, John wiley & sons, 1976. ISBN: 978-0471478607

[24] Qing Ai, Peifeng Chen, Yuxiang Feng, Yebin Xu “Growth of Pentacene-Doped p-Terphenyl Crystals by Vertical Bridgman Technique and Doping Effect on Their Characterization “Cryst. Growth Des. 2017, 17, 5, 2473–2477 https://doi.org/10.1021/acs.cgd.6b01900

[25] W. Ng, Y. Wen, M. Attwood, D. C. Jones, M. Oxborrow, N. M. Alford, D. M. Arroo, ““Maser-in-a-shoebox”: A portable plug-and-play maser device at room temperature and zero magnetic field,” *Applied Physics Letters* 2024, 124. https://doi.org/10.1063/5.0181318

[26] H. Wu, X. Xie, W. Ng, S. Mehanna, Y. Li, M. Attwood, M. Oxborrow, “Room-temperature quasi-continuous-wave pentacene maser pumped by an invasive Ce: YAG luminescent concentrator,” *Physical Review Applied* 2020, 14, 064017. https://doi.org/10.1103/PhysRevApplied.14.064017

[27] J. Breeze, K.-J. Tan, B. Richards, J. Sathian, M. Oxborrow, N. M. Alford, “Enhanced magnetic Purcell effect in room-temperature masers” *Nature Communications* 2015, 6, 6215. https://doi.org/10.1038/ncomms7215

Supporting Information

# Titanium-based ceramic dielectric resonators for use in 1.45 GHz room-temperature masers

*Yongqiang Wen[1], Margaux Rouaud[2], Michael Newns[1], Despina Achilleos[1], Sergey Siaber[1], Shilin Xu[3], Wentao Wang[4], Max Attwood[1,5], Wern Ng[6], Stephen Hanham[1], Mark Oxborrow[1], Daan M. Arroo[1], Neil Alford[1*]*

*[1] Department of Materials, Imperial College London, Exhibition Road, London SW7 2AZ*

*[2] ENSICAEN 6 boulevard Maréchal Juin*

*[3] Department of Chemistry, University of Edinburgh, UK*

*[4] Department of Physics, The Chinese University of Hong Kong*

*[5] Department of Chemistry, Massachusetts Institute of Technology, Cambridge, MA, 02139, USA*

*[6] University of California, Berkeley United States*

E-mail: n.alford@imperial.ac.uk

## A. Material Selection and X-Ray Diffraction

$TiO_2$ is a bulk commodity used in many applications such as paint pigments and sunscreens. The $TiO_2$ powder used for this study was the CR-EL (chloride process) rutile powder manufactured by Ishihara Sangyo Kaisha (ISK) Ltd. with a purity of 99.97 %. $SrTiO_3$ (STO) powder was obtained from TPL Inc. Albuquerque, USA and $CaTiO_3$ (CTO) powder (purity 99%) was obtained from Luoyang Tongrun Info Technology Co., China. The surface area of the $TiO_2$, STO and CTO powders was 5.21 $m^2/g$, 4.07 $m^2/g$ and 3.88 $m^2/g$ respectively yielding equivalent particle diameters of 0.22 μm, 0.34 μm and 0.39 μm respectively. The surface areas were determined using BET gas ($N_2$) adsorption by Oxford Materials Characterization Service, University of Oxford. The X-Ray diffractometry of each powder is shown in Figure S1.

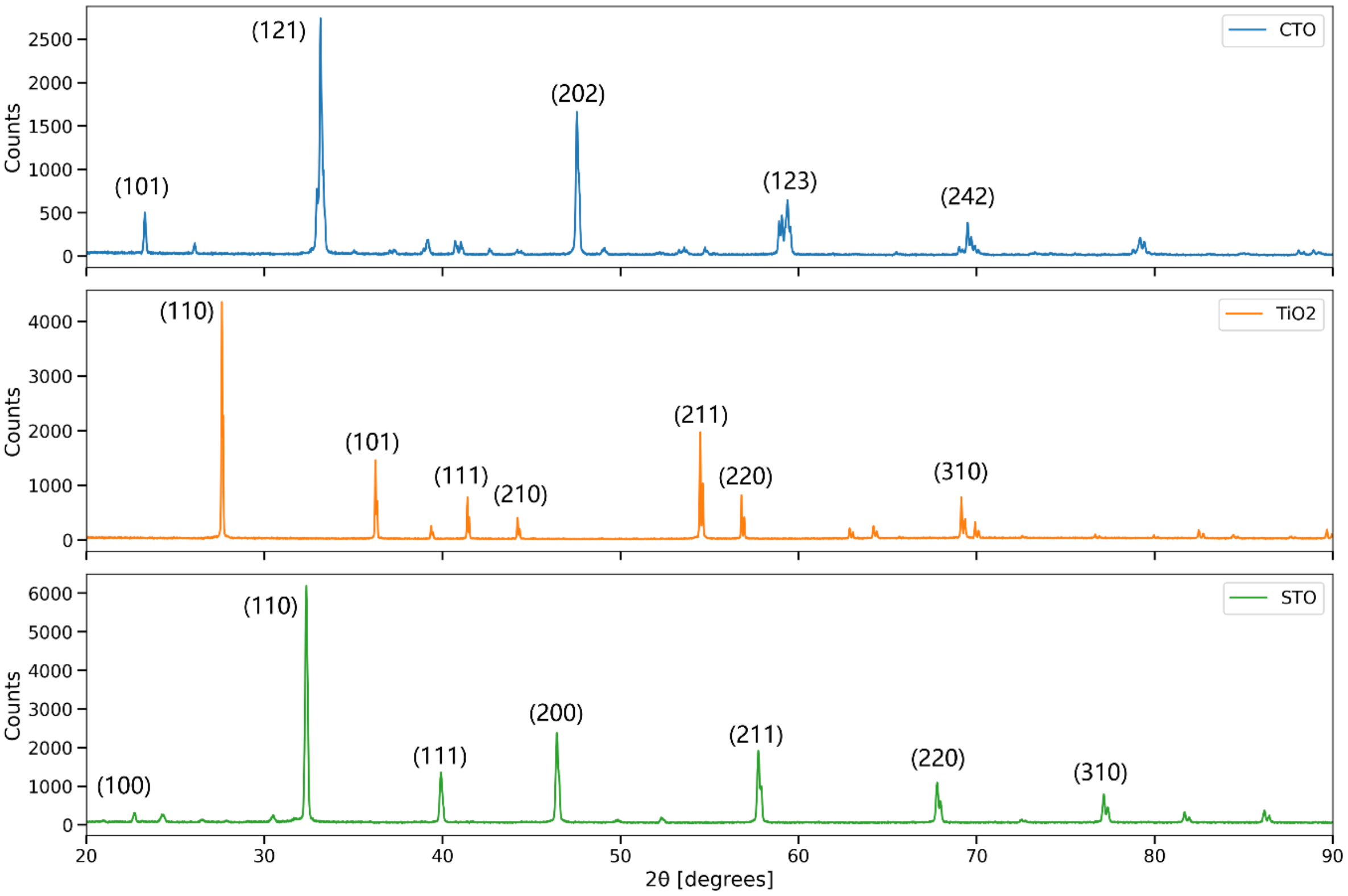

Figure S1. X-ray diffraction spectrum of the TiO2, CTO and the STO ceramic resonators.

## B. Electromagnetic Modelling

The RF module from COMSOL was used to simulate the dielectric resonators in a copper cavity. Dielectric resonators were modelled as cylindrical rings using custom RF materials whose dielectric constant and loss tangent were treated as parameters fixed by experiment.

The copper cavity was modelled a cylindrical impedance boundary condition. The Pc:PTP is modelled as a cylinder positioned in the hole of the dielectric resonator.

The unloaded Q factor is obtained using a global evaluation section. The magnetic mode volume and the filling factor were evaluated using volume maxima and volume integrals over specific domains under evaluation groups, using equation S5. Models and corresponding studies are available upon reasonable request.

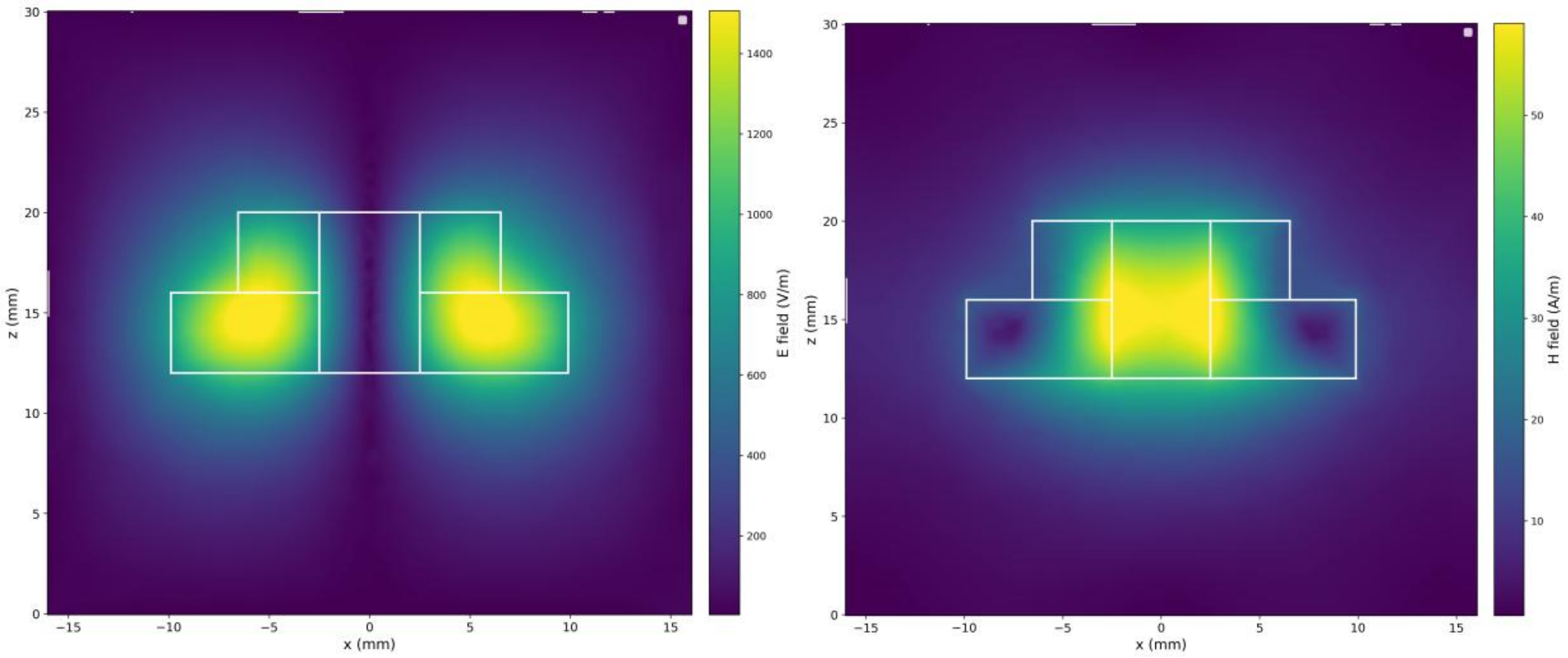

Figure S2. The H field norm, left, and E field, right, norm cross-sectional plots of the ceramic composite resonator. The Pc:PTP is modeled as a cylinder at the center. The H field norm is dominant in the Pc:PTP, center region. The E field norm is at the bigger ceramic disk in the stacked composite resonator.

## C. Estimation of Effective Spin Number

The effective spin number is the total number of inverted pentacene spins available for participation in masing. We obtain an estimate for this parameter by estimating the number of successfully inverted pentacene molecules, $N_{eff}$, under plausible photophysical parameters.

$$N_{eff} = N_{ph}(1 - R)\alpha, \quad \alpha = \mu\eta_{ISC}\eta_{Inv}\eta_f$$

The laser pulse has 30 mJ per pulse at 532 nm, so the number of pump photons, $N_{ph}$, is estimated to be $8 \times 10^{16}$ per pulse. It is assumed that the spot size of the laser fills the top area of the cylindrical Pc:PTP sample. The Pc:PTP is taken to have a refractive index of 1.63, giving a reflection coefficient, R, of 5.7% at normal incidence. The volume concentration of the pentacene for 0.1% doping in para-terphenyl is $3.22 \times 10^{18}$ $cm^{-3}$. The absorption cross section of the pentacene at 532 nm is $2 \cdot 10^{-17}$ $cm^2$. Following the Beer-Lambert law, the laser reduces its intensity by 63% at a depth of 0.155 mm [1]. The filling factor is integrated over an illuminated volume of the sample by taking into account of the exponential decay into the sample.

The Pc:PTP sample is considerably longer and the inverted spin number is photon number limited. It is further assumed that about 20% reduction of the photons ($\sim 6.1 \times 10^{16}$) are absorbed by pentacene molecules, which is accounted by the discount factor, $\mu$. After accounting for the pump efficiency, $\alpha$ that includes triplet yield, $\eta_{ISC}$, and the polarization the effective number of inverted pentacene spins, $\eta_{Inv}$, and the filling factor, $\eta_f$ and $\mu$, the number is on the order of $10^{14}$.

## D. Purcell Factor, Cooperativity and Strong Coupling

Purcell Factor and Cooperativity

The Purcell factor and the cooperativity are key figures of merit when considering masers (and lasers). The Purcell factor, which is the ratio of the emission rate of a spin emitter in the ceramic resonator plus Pc:PTP environment to the spin in a Pc:PTP without the resonator, is proportional to the ratio of the $Q_L$ factor of the resonator to the electromagnetic mode volume. The cooperativity ($C$) was calculated using Equation S1 below. The cooperativity defines a condition for masing and must exceed unity for the condition to be satisfied[2].

$$C = \frac{4\, {g_s}^2 N_{eff}}{\kappa_s \kappa_c} \qquad \text{(S1)}$$

where $g_s$ is the single spin-photon coupling (defined by equation S2 below) $N_{eff}$ represents the number of effective spin inversion (initially estimated at the order of $10^{16}$ as described in the previous section and discounted for each resonator based on its filling factor, described below), $\kappa_s$ is the transverse spin-spin dephasing rate and $\kappa_c$ is the cavity decay rate of the cavity mode, which are defined by equations S3.

The single spin-photon coupling rate is given by:

$$g_s = \gamma \sqrt{\frac{\mu_0 \hbar \omega_c}{2\, V_m}} \qquad \text{(S2)}$$

where $\gamma$ represents the gyromagnetic ratio, $\mu_0$ is the permeability of free space, $\hbar$ is the reduced Planck constant, all of which are constant, while $\omega_c$ is the angular frequency of the cavity resonance.

The spin dephasing rate, $\kappa_s$ , and cavity decay rate $\kappa_C$ were calculated separately using:

$$\kappa_s = \frac{2}{T_2^*} \qquad , \qquad \kappa_C = \frac{\omega_C}{Q_L} \qquad \text{(S3)}$$

where the spin dephasing time of the sample is obtained from Ramsey trace of a 0.1% pentacene sample, [3] where $\gamma$ represents the gyromagnetic ratio, $\mu_0$ is the permeability of free space, $\hbar$ is the reduced Planck constant.

To increase the filling factor, the sample should be placed such that it coincides with the region of greatest microwave magnetic field strength in the resonant mode, which occurs around the perimeter of the center of the dielectric bore. In previous work optical excitation is ‘side-on’ through transparent single crystal resonators and is easily adjusted to coincide with the maximum magnetic field strength. For opaque ceramic resonators we used ‘end-on’ optical excitation (see Figure 3) and in contrast to ‘side-on’ optical excitation through transparent single crystal resonators, these are not naturally co-located with the maximum magnetic field. This results in a reduction in the cooperativity which can be partially compensated for by moving the dielectric resonator with respect to the Pc:PTP crystal such that the optically excited face is roughly centered with the dielectric.

By substituting equations S2 and S3 into equation S1, the cooperativity can be expressed as:

$$C = \frac{Q_L T_2^* \gamma^2 \mu_0 \hbar}{V_m} N_{\text{eff}} \qquad \text{(S4)}$$

where the factor of $Q_L/V_m$ incorporates the Purcell factor.

COMSOL simulations were carried out as described in Section B to determine the mode volume ($V_m$) of the resonator, using the definition

$$V_m = \frac{\iiint_{Cavity} |H|^2 \, dV}{|H_{max}|^2} \qquad \qquad \eta_f = \frac{\iiint_{Sample} |H_\perp|^2 \, dV}{Vs|H_{max}|^2} \quad \text{(S5)}$$

where the integral is over the entire internal volume of the copper cavity for the mode volume and the volume of the illuminated sample, $Vs$ , for the filling factor and the $H_\perp$ stand for the perpendicular component of the magnetic field that is effective to the spin-photon coupling.

In addition to cooperativity, the Purcell factor for an ensemble of spins, $F_p$, was calculated separately, where $\omega_c$ is the free space angular frequency of the resonance of the ceramic disc, $n_{re}$ is the refractive index of the Pc:PTP.

$$F_p = \frac{3c^3 \, Q\eta_f}{2\pi\omega_c{}^3 n_{re}^3 V_m} \qquad \text{(S6)}$$

In addition to the generic Purcell factor, S6, COMSOL simulated Purcell factor is estimated while power loss of a spin in the maser resonator system and the power loss without the resonator that approximate the decay rate in inhomogeneous resonator structure.

## Strong Coupling

Where the collective coupling exceeds the mean of the cavity decay and spin-dephasing rates, the system is said to be in the “strong coupling regime”

$$g_s\sqrt{N_{eff}} \geq \frac{\kappa_c + \kappa_s}{2} \qquad \text{(S7)}$$

Equivalently, the strong-coupling threshold can be expressed in terms of the cooperativity as

$$C_{sc} = \frac{(\kappa_c + \kappa_s)^2}{\kappa_c \kappa_s} \qquad \text{(S8)}$$

such that the strong-coupling regime is reached when $C \geq C_{sc}$. Since by definition $C_{sc} \geq 4$, the cooperativity must be at least exceed this value for strong coupling to be possible.

Figure S2 shows the Q-factors and estimated effective number of spins for each sample, each with their corresponding $C = 1$ frontier. Consistent with our experimental results, the samples that mase are those whose cooperativity exceeds unity, with CTO the only resonator whose extracted $N_{eff}$ and Q place it below the threshold.

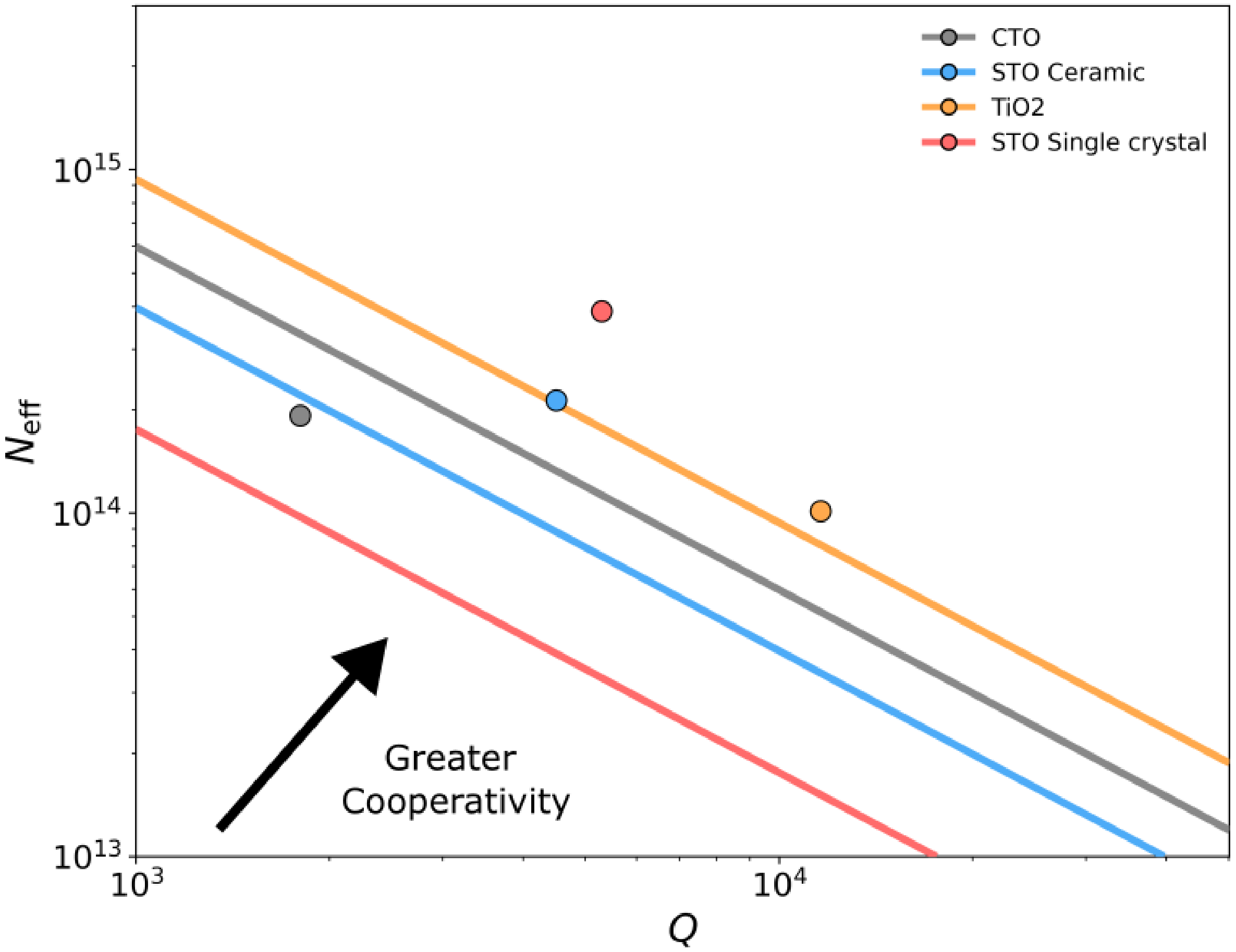

Figure S2. The four contour lines denote the $C = 1$ for the four resonators with their corresponding estimated experimentally-realised cooperativities shown as scatter points. Since cooperativity is proportional to $N_{eff}$ and Q, cooperativity increases towards the upper right corner of the figure – resonators which give a cooperativity greater than one were those for which masing output was measured.

## E. Lotka-Volterra Model

The Lotka–Volterra (LV) model comprises two nonlinear differential equations and has previously been shown to capture the dynamics of pentacene masers operating below the strong-coupling threshold[3]. The model describes the coupled evolution of the spin population inversion, (N), and the intracavity photon number, (q):

$$\frac{\mathrm{d}N}{\mathrm{d}t} = -2BNq - \Gamma_s N, \text{(S9)}$$

$$\frac{\mathrm{d}q}{\mathrm{d}t} = (BN - \Delta\omega)q. \text{ (S10)}$$

Here, ($B$) is the Einstein coefficient for stimulated emission, ($\Gamma_s$) is the spin-lattice relaxation rate and ($\Delta\omega = \omega_c/Q_L$) is the loaded cavity linewidth in angular-frequency units. Each stimulated transition adds one photon to the cavity but reduces the population inversion by two, accounting for the factor of two in Equation S9. The intracavity photon population therefore increases through stimulated emission and decreases through cavity losses.

To compare the simulated photon population with the measured signal, the output power is related to the intracavity photon number by

$$P_{\text{out}} = \frac{\beta_{\text{out}}\hbar{\omega_c}^2}{Q_0}q, \qquad V_{\text{RMS}}^2 = Z_0 P_{\text{out}} = \frac{qZ_0\beta_{\text{out}}\hbar{\omega_c}^2}{Q_0} \text{ (S11)}$$

where ($V_{\text{RMS}}$) is the RMS voltage measured across the ($Z_0 = 50\ \Omega$) oscilloscope input and ($\beta_{\text{out}}$) is the coupling coefficient of the output port. Because coupling through the other measurement port was negligible, the unloaded and loaded quality factors are related by ($Q_0 = (1 + \beta_{\text{out}})Q_L$). The measured voltage can therefore be converted to intracavity photon number using

$$q = \frac{Q_0 V_{\text{RMS}}^2}{Z_0\beta_{\text{out}}\hbar{\omega_c}^2}. \text{(S12)}$$

An initial theoretical estimate of the stimulated-emission coefficient was obtained from the standard result

$$B = \frac{\mu_0\hbar\omega_c\gamma_e^2 T_2}{4V_m} \text{(S13)}$$

where $\mu_0$ is the vacuum permeability, $\gamma_e$ is the electron gyromagnetic ratio, $T_2$ is the homogeneous transverse spin-coherence time and $V_m$ is the magnetic mode volume. Note that the homogeneous coherence time ($T_2$), which determines the resonant stimulated-transition rate in Equation S13, is distinct from the ensemble dephasing time ($T_2^*$).

The LV model can further be used to estimate the “build-up time” between the pump pulse and the onset of the maser output pulse. In the early-time limit, the LV model gives

$$q(t) \simeq q_0 \exp[(BN - \kappa_c)t]\,, \text{(S14)}$$

so that the time taken for the intracavity photon population to reach a given value $q_1$ can be approximated as

$$\tau_{\text{buildup}} \approx \frac{\ln(q_1/q_0)}{BN - \kappa_c}\,. \text{(S15)}$$

The build-up time thus depends on the net gain (BN-\kappa_c), as well as on the initial photon population.

The masing data were fitted with the LV model, treating $B$, $N$, $\Gamma_s$, $Q_L$ and $\beta_{\text{out}}$ as fitting parameters, with $Q_L$ and $\beta_{\text{out}}$ constrained to values consistent with the experimental uncertainties associated with their measurement.

Due to the degeneracy of the model and the uncertainty of the parameters, a band of possible fits are plotted as a shaded area in Figure S4. The value of $\Gamma_s$ is tightly distributed around $6 \cdot 10^4 \text{ s}^{-1}$ for all resonators. The coupling coefficient $\beta_{\text{out}}$ was estimated to be about 0.06. It is constrained to values between 0.02 to 0.12 for the fitting, which allows for measurement errors and the uncertainty in the coupling when changing the resonator between experiments.

All of the parameters except the output coupling are considered as lognormal prior distributions with the mean at the estimated values, where the $Q_L$ is fixed with a strong prior as it has the most measurement confidence and the $\beta_{\text{out}}$ is considered a uniform distributed across the possible experimental estimate. The fits are sampled using Affine Invariant Markov chain Monte Carlo ensemble sampler.[4] The most likely samples are shown as the confidence band in Figure S3, with the best fit plotted as the dashed line, that satisfy both the minimized error and closest to the physical estimated priors.

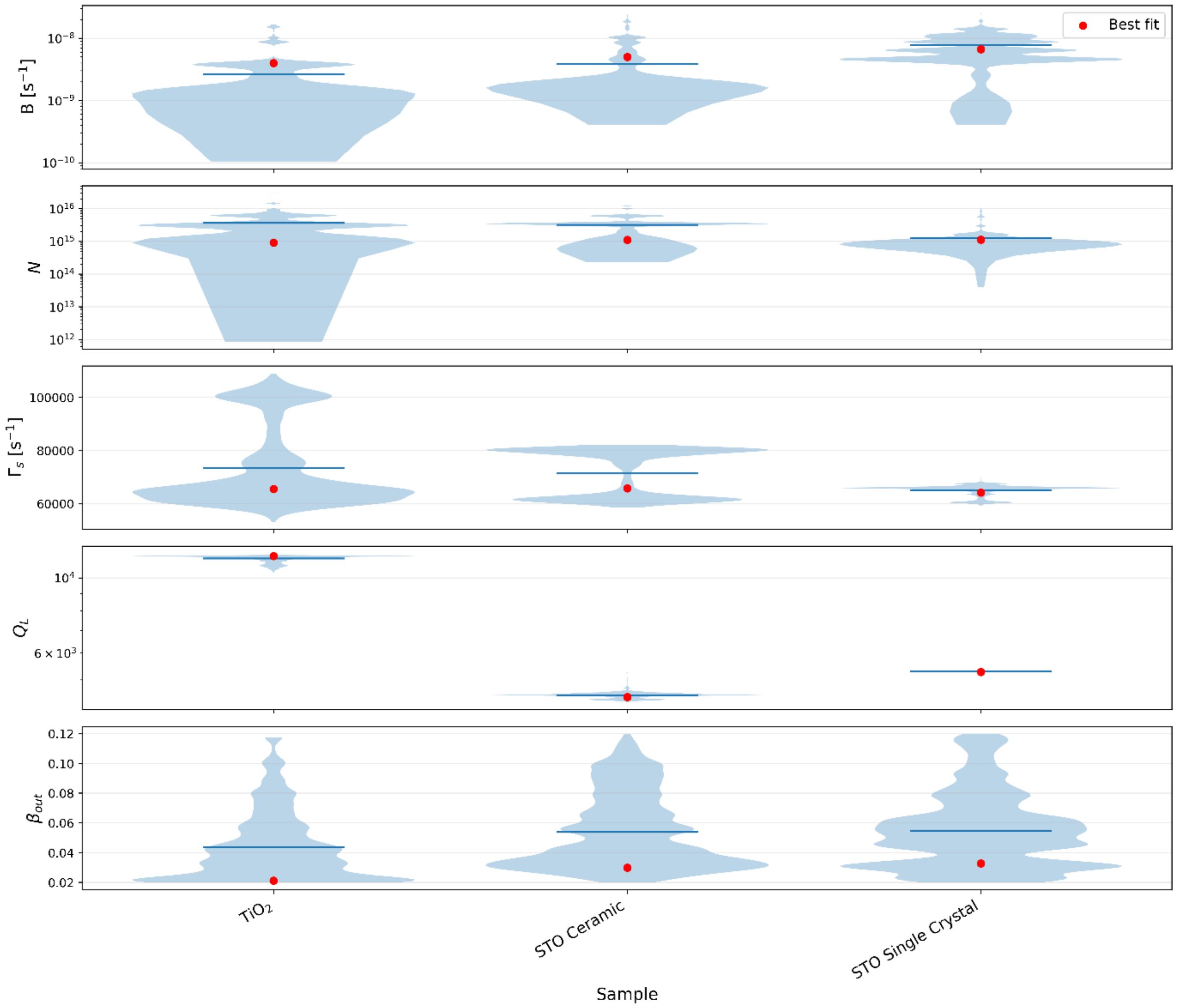

Figure S3. Violin plot showing posterior distributions of the 5 LV parameters after the fitting. The red markers show the best fit, the blue horizontal bars show the mean of the distribution.

## F. Spin Dynamics Model

Because some resonators approached the strong-coupling threshold, where the two-variable Lotka-Volterra model provides a less complete description, the maser data were also fitted using a model that explicitly tracks the populations of the three triplet sublevels. The model comprises four coupled differential equations: three describe the populations of the $T_x$, $T_y$ and $T_z$ sublevels of pentacene’s lowest triplet state, and the fourth describes the energy stored in the cavity mode resonant with the $T_x \leftrightarrow T_z$ masing transition. Although less economical in its number of dynamical variables, this model incorporates redistribution among all three triplet sublevels and can therefore describe Rabi oscillations not captured by the two-variable LV model. The equations follow the form used in Ref. [5]:

$$\frac{\mathrm{d}T_x}{\mathrm{d}t} = -W_{xz}(T_x - T_z) - W_{xy}(T_x - T_y) - k_x T_x - \Lambda E_{\mathrm{cav}}(T_x - T_z)$$

$$\frac{\mathrm{d}T_z}{\mathrm{d}t} = -W_{xz}(T_z - T_x) - W_{zy}(T_z - T_y) - k_z T_z - \Lambda E_{\mathrm{cav}}(T_z - T_x),$$

$$\frac{\mathrm{d}T_y}{\mathrm{d}t} = -W_{xy}(T_y - T_x) - W_{zy}(T_y - T_z) - k_y T_y,$$

$$\frac{\mathrm{d}E_{\mathrm{cav}}}{\mathrm{d}t} = \frac{\omega}{Q_L}[\sigma(T_x - T_z) - 1]E_{\mathrm{cav}}. \text{(S16)}$$

The effective stimulated-transition coefficient, $\Lambda$, and dimensionless gain coefficient, $\sigma$, are defined as

$$\Lambda = s_\Lambda \frac{T_2^* \mu_0 \gamma_e^2}{2V_m}, \qquad \sigma = s_\sigma \hbar Q_L N_p \Lambda, \text{(S17)}$$

where $s_\Lambda$ and $s_\sigma$ are dimensionless fitting parameters. Here, $\omega$ is the angular frequency of the cavity mode, $Q_L$ is its loaded quality factor, $V_m$ is the magnetic mode volume, $N_p$ is the total number of pentacene molecules, $\mu_0$ is the vacuum permeability, $\gamma_e$ is the electron gyromagnetic ratio and $T_2^*$ is the effective ensemble dephasing time [6]. The resonant frequency, loaded quality factor and output-port coupling were fixed experimentally, whereas the magnetic mode volume was obtained from COMSOL simulations as described above.

The observed output power is calculated from the simulated cavity energy according to

$$P_{\mathrm{obs}}(t) = \frac{\beta_{\mathrm{out}}\omega_c}{Q_0} E_{\mathrm{cav}}(t) = \frac{\beta_{\mathrm{out}}}{1 + \beta_{\mathrm{out}}} \frac{\omega_c}{Q_L} E_{\mathrm{cav}}(t), \text{(S18)}$$

where $\beta_{\mathrm{out}}$ is the output-port coupling coefficient and $Q_0 = (1 + \beta_{\mathrm{out}})Q_L$. Coupling through the other measurement port was negligible.

The initial triplet populations are

$$\begin{pmatrix} T_x(0) \\ T_y(0) \\ T_z(0) \end{pmatrix} = \alpha \begin{pmatrix} 0.475 \\ 0.100 \\ 0.050 \end{pmatrix} \text{(S19)}$$

where the relative populations are taken from the literature[7] and $\alpha$ is a fitted parameter accounting for the fraction of pentacene molecules effectively excited by the optical pulse. The initial cavity energy is taken to be the mean thermal energy of the resonant mode:

$$E_{\mathrm{cav}}(0) = E_{\mathrm{th}} = \frac{\hbar\omega_c}{\exp(\hbar\omega_c/k_BT) - 1}, \text{(S20)}$$

where $k_B$ is the Boltzmann constant and $T$ is the temperature.

The normalized population of triplet sublevel $i$ is denoted by $T_i$. Spin-lattice relaxation transfers population between sublevels $i$ and $j$ at the symmetric rate $W_{ij}$, while $k_i$ describes depopulation of sublevel $i$; these rates were taken from Ref. [8]. Stimulated emission and absorption transfer population between $T_x$ and $T_z$ at a rate proportional to $\Lambda E_{\mathrm{cav}}$. The corresponding energy transfer to or from the resonant cavity mode is governed by the population difference $T_x - T_z$, whereas cavity energy is lost at the rate $\omega/Q_L$.

The RMS power envelope of each experimental trace was fitted to $P_{\mathrm{obs}}(t)$. The parameters $\alpha, s_\Lambda$ and $s_\sigma$ were varied independently using the lsqnonlin function in MATLAB, with each dataset fitted separately. Because these parameters are correlated, their physical interpretations are not unique. Nevertheless, $\alpha$ provides a plausible measure of the optically generated triplet population, while $s_\Lambda$ and $s_\sigma$ describe departures from the nominal spin–cavity interaction and active-spin estimates. The fitted values should therefore be interpreted as effective parameters rather than direct independent measurements of optical-pumping efficiency or spin–photon coupling.

The fitting scripts are available from the authors upon reasonable request.

## G. Simulation Results

Figure S4 shows the best fits to the experimental maser output of the LV and spin dynamics models.

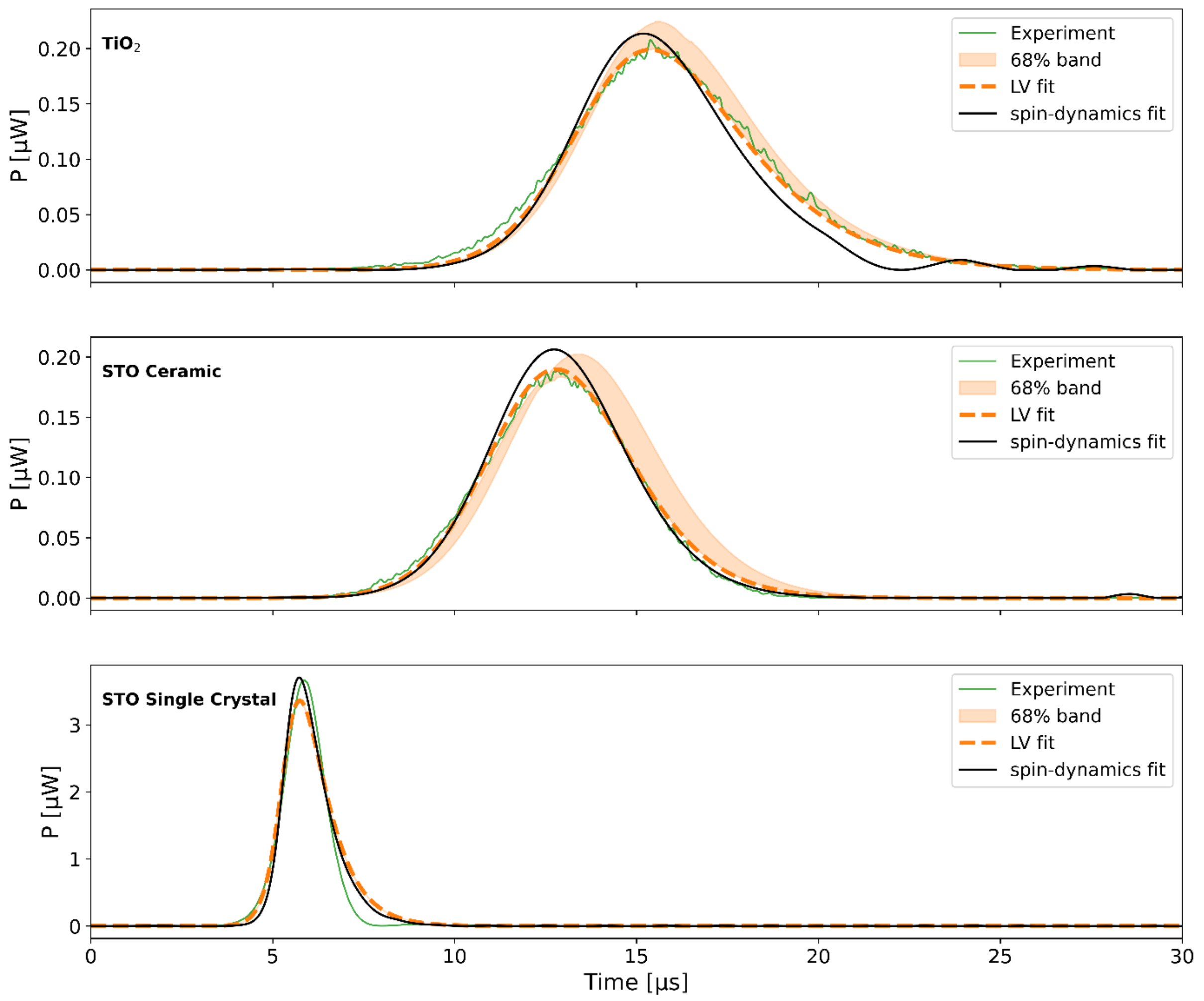

Figure S4. Measured RMS power output for the three resonators that enabled masing (green curves), with the corresponding fits and 68% credible intervals based on the LV model (orange dashed line and orange bands, respectively), and fits based on the spin dynamics model (black curves).

The LV model reproduces the principal build-up and decay envelopes of all three masing signals, with the 68% bands representing the uncertainty obtained from the posterior parameter distributions. The best-fit parameters are reported in Table S1. The fitted values of B and N are correlated and should therefore be interpreted as effective estimates rather than independent measurements. By contrast, the fitted spin-polarization relaxation rate Γs is relatively consistent across the three resonators, ranging from $6.13 \times 10^4$ to $6.98 \times 10^4$ $s^{-1}$. The inverse of the mean rate corresponds to a relaxation time of approximately 15.3 μs. The fitted stimulated-emission coefficient B is largest for single-crystal STO and smallest for $TiO_2$, broadly consistent with its inverse dependence on magnetic mode volume. The fitted N follows the same ordering, but represents the effective inverted spin population participating in masing and is therefore influenced by optical-pumping efficiency and overlap with the microwave magnetic field, rather than by dielectric permittivity directly. The fitted loaded quality factors and output-port coupling coefficients remained consistent with their experimentally constrained values. The LV model fitted parameters reflected the smaller mode volume of the STO single crystal with the largest B and the largest filling factor of the STO single crystal with the largest $N$ .

**Table S1.** The best fit parameters of the three masing resonators according to the LV model.

| Resonators materials | $B$ [$s^{-1}$] | $N$ | $\Gamma_s$ [$s^{-1}$] | $Q_L$ | $\beta_{out}$ |
| --- | --- | --- | --- | --- | --- |
| STO ceramic | $4.96 \cdot 10^{-9}$ | $1.12 \cdot 10^{15}$ | $6.53 \cdot 10^{4}$ | 4500 | 0.029 |
| $TiO_2$ | $3.81 \cdot 10^{-9}$ | $0.99 \cdot 10^{15}$ | $6.98 \cdot 10^{4}$ | 11600 | 0.022 |
| STO single crystal | $6.13 \cdot 10^{-9}$ | $1.21 \cdot 10^{15}$ | $6.13 \cdot 10^{4}$ | 5300 | 0.030 |

However, the LV model does not capture the power oscillations seen in the single crystal STO (more clearly visible in main text Figure 4), and the amplitude of the envelope of the fit is slightly distorted and deviates from the data and the spin dynamics fit.

The three masing signals were separately fitted to a classical simulation of the cavity energy evolution using a 3-level spin dynamics model coupled to the resonant mode, described in detail above. These equations are fitted to the data by three phenomenological parameters which respectively scale the number of active spins, the stimulated emission rate and the maser gain.

In each case the fitted number of active pentacene molecules is simulated to be significantly lower than the number expected in the sample, indicating incomplete optical pumping. This is an expected disadvantage of laser excitation due to the low optical penetration depth in Pc:PTP [4] .The rate of stimulated emission on the other hand is higher than anticipated. This is likely indicative of the part of the sample receiving the optical excitation being located in an area of greater than average magnetic field strength. This would indicate that end-on optical excitation (required by opaque ceramic resonators) can be used to efficiently target the most magnetically active areas of the sample. As expected, the spin dynamics model better captures the shape of the output pulse envelope for the single crystal STO resonator, whose estimated cooperativity places it in the strong coupling regime.

## References

[1] Iinuma, Masataka. "Dynamic nuclear polarization at high temperature for polarized proton target." a dessertation submitted in partial fulfillment of requirements for a Doctor of Science Degree, located at URL: http://hdl. handle. net/2433/59302 (1997).

[2] A. Mena, S. K. Mann, A. Cowley-Semple, E. Bryan, S. Heutz, D. R. McCamey, M. Attwood, S. L. Bayliss, “Room-temperature optically detected coherent control of molecular spins,” *Physical review letters* 2024, 133, 120801. https://doi.org/10.1103/PhysRevLett.133.120801

[3] E. Salvadori, J. D. Breeze, K.-J. Tan, J. Sathian, B. Richards, M. W. Fung, G. Wolfowicz, M. Oxborrow, N. M. Alford, C. W. Kay, “Nanosecond time-resolved characterization of a pentacene-based room-temperature MASER,” *Scientific reports* 2017, 7, 41836. https://doi.org/10.1038/srep41836

[4] K. Takeda, K. Takegoshi, T. Terao, “Zero-field electron spin resonance and theoretical studies of light penetration into single crystal and polycrystalline material doped with molecules photoexcitable to the triplet state via intersystem crossing,” *The Journal of chemical physics* 2002, 117, 4940. https://doi.org/10.1063/1.1499124

[5] Siegman, A.E. and Hagger, H.J., 964. *Microwave Solid-state Masers*. ISBN-10 1124094113

[6] Mena, A., Mann, S.K., Cowley-Semple, A., Bryan, E., Heutz, S., McCamey, D.R., Attwood, M. and Bayliss, S.L., 2024. “Room-temperature optically detected coherent control of molecular spins,” *Physical review letters*, *133*(12), p.120801. https://doi.org/10.1103/PhysRevLett.133.120801

[7] Wu, H., Ng, W., Mirkhanov, S., Amirzhan, A., Nitnara, S. and Oxborrow, M., 2019. “Unraveling the room-temperature spin dynamics of photoexcited pentacene in its lowest triplet state at zero field,” *The Journal of Physical Chemistry C*, *123*(39), pp.24275-24279. 10.1021/acs.jpcc.9b08439

[8] Foreman-Mackey, Daniel, et al. "emcee: the MCMC hammer," *Publications of the Astronomical Society of the Pacific* 125.925 (2013): 306. 10.1086/670067